\documentclass[11pt]{article}
\usepackage[T1]{fontenc}
\usepackage{lmodern,microtype,amsmath,amssymb,amsthm,mathtools,booktabs}
\usepackage[margin=1in]{geometry}
\usepackage{tikz}
\usepackage{xcolor}
\usepackage[colorlinks=true,allcolors=blue!48!black]{hyperref}
\newtheorem{theorem}{Theorem}

\newtheorem{corollary}[theorem]{Corollary}
\newtheorem{lemma}[theorem]{Lemma}
\theoremstyle{remark}
\newtheorem*{remark}{Remark}
\newcommand{\E}{\mathbb E}
\newcommand{\TV}{\mathrm{TV}}
\newcommand{\id}{\mathrm{id}}
\newcommand{\Cov}{\operatorname{Cov}}
\newcommand{\cB}{\mathcal B}
\newcommand{\cE}{\mathcal E}
\newcommand{\cN}{\mathcal N}
\newcommand{\cQ}{\mathcal Q}
\newcommand{\one}{\boldsymbol 1}
\title{How Many Coin Flips Does It Take to Shuffle a Deck?}
\date{}
\author{Jacob Platnick, Emile Anand\\ \\ Georgia Institute of Technology}
\begin{document}
\maketitle
\begin{abstract}
A fair adjacent swap exchanges two neighboring cards with probability $1/2$. How many such swaps does it take to shuffle a deck of $n$ cards, and how many rounds of swaps done in parallel? Using as few swaps as possible takes $(1/24+o(1))\,n^3\log n$ of them, and using as few rounds as possible takes $(1/\pi^2+o(1))\,n^2\log n$ rounds, but no single network achieves both at once. We characterize the exact tradeoff between the two, which is a curve that starts as a parabola and ends as a cosine arch, and we show how often an optimal network must use each pair of neighboring positions. Our lower bound holds for every network, and its proof shows that swapping in order mixes twice as fast as a naive estimate suggests, for the same reason that Gauss-Seidel converges twice as fast as Jacobi. We also show that every fixed sweep order has the same cutoff, settling the one-directional case of a conjecture of Nam and Nestoridi, and that at every deck size, alternating full odd and even rounds is within one round of the best possible.
\end{abstract}

\section{Introduction}

Take a deck of $n$ distinct cards at positions $1,\dots,n$, and for $1\le i\le n-1$ call the pair of positions $i$ and $i+1$ \emph{bond} $i$. A \emph{fair swap} at bond $i$ flips a fair coin and, on heads, exchanges the cards at positions $i$ and $i+1$. A \emph{network} is a deterministic sequence of layers. Each layer is a set of bonds, no two of which share a position, so the swaps in a layer can be carried out at the same time. All coins are independent. The \emph{size} of a network is its number of swaps, including those whose coins say to do nothing, and its \emph{depth} is its number of layers. We measure the total variation distance between the final deck and the uniform distribution on all $n!$ orderings. It is the same for every starting order, because the network applies a random permutation that does not depend on the deck. In the algorithms literature such objects are called switching networks and a fair swap is called a switch \cite{czumaj}, or lazy swap \cite{angel}.

Card shuffling has guided the theory of mixing times from the start \cite{aldous-diaconis,diaconis-shahshahani,diaconis-cutoff,levin-peres}. The closest classical relative of our model is the random adjacent transposition shuffle. Diaconis and Saloff-Coste showed by comparison that order $n^3\log n$ steps suffice \cite{diaconis-saloffcoste}, Wilson found the right order with a lower bound method based on an eigenfunction of the mean motion of the deck \cite{wilson}, and Lacoin proved cutoff \cite{lacoin}. The low cards in this shuffle perform a symmetric simple exclusion process \cite{morris-exclusion,oliveira}, and the spectral gap of the whole shuffle equals that of a single random walk on the path \cite{clr}.\looseness=-1

In a switching network the pairs are fixed in advance and the only randomness is in the coins. With unrestricted wiring, Czumaj constructs networks with $O(n\log n)$ swaps and depth $O(\log^2 n)$ that reach inverse polynomial error \cite{czumaj}, see also \cite{czumaj-kutylowski}. The Thorp shuffle is a network of this kind. It mixes in a polylogarithmic number of rounds \cite{morris-thorp} and has been used to encipher messages on small domains \cite{mrs}. Mironov gives a high probability bound for a public random schedule of unrestricted pairings \cite{mironov}. With adjacent wiring and tunable probabilities, Angel and Holroyd characterize the shortest networks that produce an exactly uniform deck, which have $\binom n2$ swaps \cite{angel}. Networks of adjacent comparators are classical in sorting \cite{knuth,ahrv}. Requiring adjacent swaps with fair coins changes the problem. Adjacency limits how far a card can travel in one layer, and fairness makes each swap replace the expected height of the deck at its bond by the average of the neighboring heights, which is the rule all our bounds are built on.

Several parts of the answer appear in earlier work. Bubley and Dyer used bond probabilities proportional to $i(n-i)$ \cite{bubley}, and Wilson compared these, uniform probabilities, and alternating odd and even sweeps \cite{wilson}. For a single walker on a path, the fastest discrete-time chain is the uniform one \cite{bdsx,bdx}, while the best continuous-time rates with a fixed total rate follow a parabola \cite{sun}. The two ends of our curve mirror these two answers. Lacoin developed the height and skeleton methods that we rely on \cite{lacoin}. Systematic scans have been analyzed for Metropolis chains \cite{diaconis-ram} and for semi-random transposition shuffles \cite{mps}, and Peres and Winkler showed that for monotone systems started from the top state leaving out updates cannot speed up mixing \cite{peres}. Nam and Nestoridi proved cutoff for cyclic adjacent transposition scans whose direction is chosen at random, and conjectured the same cutoff for scans that always move left to right \cite{nam}. For the averaging of numbers, randomized \cite{boyd-gossip} and periodic \cite{anderson,liu} gossip schedules are well studied, and on trees, schedules that use each edge once per period converge at a rate that does not depend on the order \cite{anderson}.\looseness=-1

We optimize over all networks of fair adjacent swaps, with no assumption of periodicity or homogeneity. Using the bonds unevenly lowers the size, since bonds near the ends of the deck need less work. But bonds near the center then compete for room in each layer, and that costs depth. Theorem~\ref{th:main} identifies the best compromise at every depth.

\subsection{The tradeoff}\label{sec:tradeoff}
All logarithms are natural. Fix $\eta>0$, let $0<\varepsilon_n\le1-\eta$ be the required accuracy, and let
\[
 W_n=\log(n/\varepsilon_n^2).
\]
For a network on $n$ cards we write $d_n$ for its depth and $m_n$ for its size. A pair $(D,S)$ of nonnegative numbers is \emph{feasible} if there are networks, one for each $n$, whose distance from uniform is at most $\varepsilon_n$ for all large $n$ and which satisfy $d_n\le(D+o(1))\,n^2W_n$ and $m_n\le(S+o(1))\,n^3W_n$. For a fixed accuracy $\varepsilon$ we have $W_n=\log n+O(1)$, so the scales are just $n^2\log n$ and $n^3\log n$. Throughout the paper $D_0=1/\pi^2$ and $D_1=1/8$.

\begin{theorem}\label{th:main}
A pair $(D,S)$ is feasible if and only if $D\ge D_0$ and $S\ge S_*(D)$, where the function $S_*$ is defined as follows. For $D\ge D_1$ we have $S_*(D)=1/24$, and at the other end $S_*(D_0)=1/(2\pi^2)$. For $D_0<D<D_1$ the equation
\begin{equation}\label{eq:y}
 y+\arctan\Bigl(\frac1y-\frac y2\Bigr)=\frac1{2\sqrt D}
\end{equation}
has exactly one solution $y\in(0,\sqrt2)$, and with $b=\sqrt D\,y$ we have
\begin{equation}\label{eq:front}
 S_*(D)=\frac{D(1-b)}2+\frac{b^3}{12}.
\end{equation}
Every point on the boundary is attained to first order by networks built in Section~\ref{sec:construct}. For a fixed accuracy, their distance from uniform can be made to tend to zero.
\end{theorem}

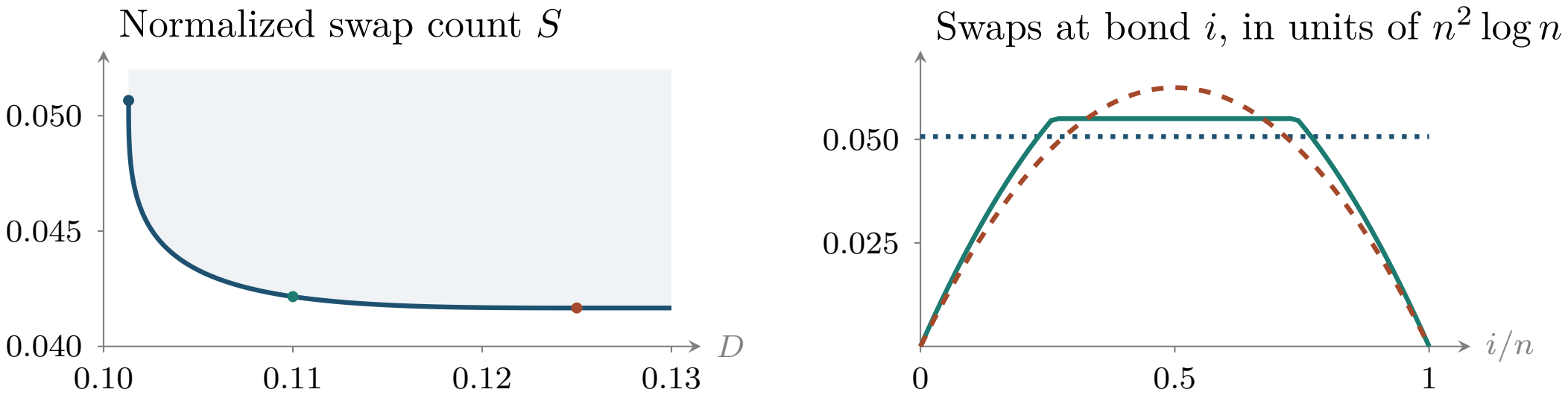
\begin{figure}[tb]
\centering
\begin{tikzpicture}[x=1.05cm,y=1.05cm,every node/.style={font=\scriptsize},>=stealth]
\definecolor{deep}{RGB}{30,81,112}
\definecolor{warm}{RGB}{165,73,43}
\definecolor{mid}{RGB}{28,123,112}
\begin{scope}
\node[anchor=west,font=\small] at (0,2.7) {Normalized swap count $S$};
\fill[deep!7] (0.2114,2.3400) -- (0.2114,2.0788) -- plot coordinates {(0.2114,2.0788) (0.2119,1.9174) (0.2133,1.8234) (0.2156,1.7452) (0.2189,1.6762) (0.2231,1.6134) (0.2282,1.5555) (0.2343,1.5014) (0.2413,1.4506) (0.2493,1.4025) (0.2582,1.3569) (0.2680,1.3134) (0.2787,1.2719) (0.2904,1.2322) (0.3031,1.1942) (0.3166,1.1577) (0.3311,1.1226) (0.3466,1.0889) (0.3629,1.0565) (0.3802,1.0252) (0.3985,0.9951) (0.4177,0.9661) (0.4378,0.9381) (0.4588,0.9111) (0.4808,0.8851) (0.5037,0.8600) (0.5276,0.8357) (0.5524,0.8124) (0.5781,0.7898) (0.6048,0.7680) (0.6323,0.7470) (0.6609,0.7268) (0.6903,0.7073) (0.7207,0.6884) (0.7521,0.6703) (0.7844,0.6528) (0.8176,0.6359) (0.8517,0.6197) (0.8868,0.6041) (0.9228,0.5890) (0.9598,0.5746) (0.9976,0.5607) (1.0365,0.5473) (1.0762,0.5345) (1.1169,0.5222) (1.1585,0.5104) (1.2011,0.4991) (1.2446,0.4882) (1.2890,0.4778) (1.3344,0.4679) (1.3807,0.4584) (1.4280,0.4494) (1.4761,0.4407) (1.5252,0.4325) (1.5753,0.4247) (1.6263,0.4172) (1.6782,0.4102) (1.7310,0.4035) (1.7848,0.3971) (1.8396,0.3911) (1.8952,0.3855) (1.9518,0.3801) (2.0093,0.3751) (2.0678,0.3704) (2.1272,0.3660) (2.1875,0.3618) (2.2488,0.3580) (2.3110,0.3544) (2.3742,0.3511) (2.4383,0.3480) (2.5033,0.3452) (2.5692,0.3426) (2.6361,0.3402) (2.7039,0.3381) (2.7727,0.3361) (2.8424,0.3344) (2.9130,0.3328) (2.9846,0.3314) (3.0571,0.3302) (3.1305,0.3291) (3.2049,0.3282) (3.2802,0.3274) (3.3564,0.3268) (3.4336,0.3263) (3.5117,0.3258) (3.5907,0.3255) (3.6707,0.3253) (3.7516,0.3251) (3.8335,0.3250) (3.9163,0.3250) (4.0000,0.3250)} -- (4.8000,0.3250) -- (4.8000,2.3400) -- cycle;
\draw[->,gray] (0,0)--(5.05,0) node[right] {$D$};
\draw[->,gray] (0,0)--(0,2.5);
\draw[gray] (0.0000,0.0000)-- +(0,-.05) node[below,black] {0.10};
\draw[gray] (1.6000,0.0000)-- +(0,-.05) node[below,black] {0.11};
\draw[gray] (3.2000,0.0000)-- +(0,-.05) node[below,black] {0.12};
\draw[gray] (4.8000,0.0000)-- +(0,-.05) node[below,black] {0.13};
\draw[gray] (0.0000,0.0000)-- +(-.05,0) node[left,black] {0.040};
\draw[gray] (0.0000,0.9750)-- +(-.05,0) node[left,black] {0.045};
\draw[gray] (0.0000,1.9500)-- +(-.05,0) node[left,black] {0.050};
\draw[deep,very thick] plot coordinates {(0.2114,2.0788) (0.2119,1.9174) (0.2133,1.8234) (0.2156,1.7452) (0.2189,1.6762) (0.2231,1.6134) (0.2282,1.5555) (0.2343,1.5014) (0.2413,1.4506) (0.2493,1.4025) (0.2582,1.3569) (0.2680,1.3134) (0.2787,1.2719) (0.2904,1.2322) (0.3031,1.1942) (0.3166,1.1577) (0.3311,1.1226) (0.3466,1.0889) (0.3629,1.0565) (0.3802,1.0252) (0.3985,0.9951) (0.4177,0.9661) (0.4378,0.9381) (0.4588,0.9111) (0.4808,0.8851) (0.5037,0.8600) (0.5276,0.8357) (0.5524,0.8124) (0.5781,0.7898) (0.6048,0.7680) (0.6323,0.7470) (0.6609,0.7268) (0.6903,0.7073) (0.7207,0.6884) (0.7521,0.6703) (0.7844,0.6528) (0.8176,0.6359) (0.8517,0.6197) (0.8868,0.6041) (0.9228,0.5890) (0.9598,0.5746) (0.9976,0.5607) (1.0365,0.5473) (1.0762,0.5345) (1.1169,0.5222) (1.1585,0.5104) (1.2011,0.4991) (1.2446,0.4882) (1.2890,0.4778) (1.3344,0.4679) (1.3807,0.4584) (1.4280,0.4494) (1.4761,0.4407) (1.5252,0.4325) (1.5753,0.4247) (1.6263,0.4172) (1.6782,0.4102) (1.7310,0.4035) (1.7848,0.3971) (1.8396,0.3911) (1.8952,0.3855) (1.9518,0.3801) (2.0093,0.3751) (2.0678,0.3704) (2.1272,0.3660) (2.1875,0.3618) (2.2488,0.3580) (2.3110,0.3544) (2.3742,0.3511) (2.4383,0.3480) (2.5033,0.3452) (2.5692,0.3426) (2.6361,0.3402) (2.7039,0.3381) (2.7727,0.3361) (2.8424,0.3344) (2.9130,0.3328) (2.9846,0.3314) (3.0571,0.3302) (3.1305,0.3291) (3.2049,0.3282) (3.2802,0.3274) (3.3564,0.3268) (3.4336,0.3263) (3.5117,0.3258) (3.5907,0.3255) (3.6707,0.3253) (3.7516,0.3251) (3.8335,0.3250) (3.9163,0.3250) (4.0000,0.3250)} -- (4.8000,0.3250);
\fill[deep] (0.2114,2.0788) circle (1.4pt);
\fill[mid] (1.6000,0.4210) circle (1.4pt);
\fill[warm] (4.0000,0.3250) circle (1.4pt);
\end{scope}
\begin{scope}[xshift=7.25cm]
\node[anchor=west,font=\small] at (0,2.7) {Swaps at bond $i$, in units of $n^2\log n$};
\draw[->,gray] (0,0)--(4.65,0) node[right] {$i/n$};
\draw[->,gray] (0,0)--(0,2.5);
\draw[gray] (0.0000,0.0000)-- +(0,-.05) node[below,black] {0};
\draw[gray] (2.1500,0.0000)-- +(0,-.05) node[below,black] {0.5};
\draw[gray] (4.3000,0.0000)-- +(0,-.05) node[below,black] {1};
\draw[gray] (0.0000,0.8750)-- +(-.05,0) node[left,black] {0.025};
\draw[gray] (0.0000,1.7500)-- +(-.05,0) node[left,black] {0.050};
\draw[deep,very thick,dotted] plot coordinates {(0.0000,1.7731) (0.0614,1.7731) (0.1229,1.7731) (0.1843,1.7731) (0.2457,1.7731) (0.3071,1.7731) (0.3686,1.7731) (0.4300,1.7731) (0.4914,1.7731) (0.5529,1.7731) (0.6143,1.7731) (0.6757,1.7731) (0.7371,1.7731) (0.7986,1.7731) (0.8600,1.7731) (0.9214,1.7731) (0.9829,1.7731) (1.0443,1.7731) (1.1057,1.7731) (1.1671,1.7731) (1.2286,1.7731) (1.2900,1.7731) (1.3514,1.7731) (1.4129,1.7731) (1.4743,1.7731) (1.5357,1.7731) (1.5971,1.7731) (1.6586,1.7731) (1.7200,1.7731) (1.7814,1.7731) (1.8429,1.7731) (1.9043,1.7731) (1.9657,1.7731) (2.0271,1.7731) (2.0886,1.7731) (2.1500,1.7731) (2.2114,1.7731) (2.2729,1.7731) (2.3343,1.7731) (2.3957,1.7731) (2.4571,1.7731) (2.5186,1.7731) (2.5800,1.7731) (2.6414,1.7731) (2.7029,1.7731) (2.7643,1.7731) (2.8257,1.7731) (2.8871,1.7731) (2.9486,1.7731) (3.0100,1.7731) (3.0714,1.7731) (3.1329,1.7731) (3.1943,1.7731) (3.2557,1.7731) (3.3171,1.7731) (3.3786,1.7731) (3.4400,1.7731) (3.5014,1.7731) (3.5629,1.7731) (3.6243,1.7731) (3.6857,1.7731) (3.7471,1.7731) (3.8086,1.7731) (3.8700,1.7731) (3.9314,1.7731) (3.9929,1.7731) (4.0543,1.7731) (4.1157,1.7731) (4.1771,1.7731) (4.2386,1.7731) (4.3000,1.7731)};
\draw[mid,very thick,solid] plot coordinates {(0.0000,0.0000) (0.0614,0.1364) (0.1229,0.2693) (0.1843,0.3986) (0.2457,0.5243) (0.3071,0.6465) (0.3686,0.7651) (0.4300,0.8801) (0.4914,0.9915) (0.5529,1.0994) (0.6143,1.2037) (0.6757,1.3044) (0.7371,1.4016) (0.7986,1.4952) (0.8600,1.5852) (0.9214,1.6716) (0.9829,1.7545) (1.0443,1.8338) (1.1057,1.9095) (1.1671,1.9250) (1.2286,1.9250) (1.2900,1.9250) (1.3514,1.9250) (1.4129,1.9250) (1.4743,1.9250) (1.5357,1.9250) (1.5971,1.9250) (1.6586,1.9250) (1.7200,1.9250) (1.7814,1.9250) (1.8429,1.9250) (1.9043,1.9250) (1.9657,1.9250) (2.0271,1.9250) (2.0886,1.9250) (2.1500,1.9250) (2.2114,1.9250) (2.2729,1.9250) (2.3343,1.9250) (2.3957,1.9250) (2.4571,1.9250) (2.5186,1.9250) (2.5800,1.9250) (2.6414,1.9250) (2.7029,1.9250) (2.7643,1.9250) (2.8257,1.9250) (2.8871,1.9250) (2.9486,1.9250) (3.0100,1.9250) (3.0714,1.9250) (3.1329,1.9250) (3.1943,1.9095) (3.2557,1.8338) (3.3171,1.7545) (3.3786,1.6716) (3.4400,1.5852) (3.5014,1.4952) (3.5629,1.4016) (3.6243,1.3044) (3.6857,1.2037) (3.7471,1.0994) (3.8086,0.9915) (3.8700,0.8801) (3.9314,0.7651) (3.9929,0.6465) (4.0543,0.5243) (4.1157,0.3986) (4.1771,0.2693) (4.2386,0.1364) (4.3000,0.0000)};
\draw[warm,very thick,dashed] plot coordinates {(0.0000,0.0000) (0.0614,0.1232) (0.1229,0.2429) (0.1843,0.3589) (0.2457,0.4714) (0.3071,0.5804) (0.3686,0.6857) (0.4300,0.7875) (0.4914,0.8857) (0.5529,0.9804) (0.6143,1.0714) (0.6757,1.1589) (0.7371,1.2429) (0.7986,1.3232) (0.8600,1.4000) (0.9214,1.4732) (0.9829,1.5429) (1.0443,1.6089) (1.1057,1.6714) (1.1671,1.7304) (1.2286,1.7857) (1.2900,1.8375) (1.3514,1.8857) (1.4129,1.9304) (1.4743,1.9714) (1.5357,2.0089) (1.5971,2.0429) (1.6586,2.0732) (1.7200,2.1000) (1.7814,2.1232) (1.8429,2.1429) (1.9043,2.1589) (1.9657,2.1714) (2.0271,2.1804) (2.0886,2.1857) (2.1500,2.1875) (2.2114,2.1857) (2.2729,2.1804) (2.3343,2.1714) (2.3957,2.1589) (2.4571,2.1429) (2.5186,2.1232) (2.5800,2.1000) (2.6414,2.0732) (2.7029,2.0429) (2.7643,2.0089) (2.8257,1.9714) (2.8871,1.9304) (2.9486,1.8857) (3.0100,1.8375) (3.0714,1.7857) (3.1329,1.7304) (3.1943,1.6714) (3.2557,1.6089) (3.3171,1.5429) (3.3786,1.4732) (3.4400,1.4000) (3.5014,1.3232) (3.5629,1.2429) (3.6243,1.1589) (3.6857,1.0714) (3.7471,0.9804) (3.8086,0.8857) (3.8700,0.7875) (3.9314,0.6857) (3.9929,0.5804) (4.0543,0.4714) (4.1157,0.3589) (4.1771,0.2429) (4.2386,0.1232) (4.3000,0.0000)};
\end{scope}
\end{tikzpicture}
\caption{Left, the lower boundary of the feasible region. Right, how often an optimal network uses each bond, for $D=1/\pi^2$ (dotted), $D=0.11$ (solid) and $D=1/8$ (dashed). At intermediate depths the central bonds are used about once every two layers, as often as the layers allow, and bonds closer to the ends are used less and less.}\label{fig:frontier}
\end{figure}

At the two ends, $(1/24+o(1))n^3\log n$ swaps are necessary and sufficient if only size matters, and this needs depth $(D_1+o(1))n^2\log n$. If only depth matters, $(D_0+o(1))n^2\log n$ layers are necessary and sufficient, and such shallow networks need at least $(1/(2\pi^2)-o(1))n^3\log n$ swaps, about $22$ percent more. Asking for error $n^{-\gamma}$ multiplies both scales by $1+2\gamma$. Figure~\ref{fig:frontier} shows the curve and how the optimal use of the bonds changes along it.

\subsection{Where the curve comes from}\label{sec:heuristic}
We first give a heuristic account of Theorem~\ref{th:main}. Fix a threshold $k$, call the cards with labels at most $k$ \emph{low}, and let $h_i$ be the expected number of low cards among the first $i$ positions minus its uniform value $ik/n$. A fair swap at bond $i$ replaces $h_i$ by $(h_{i-1}+h_{i+1})/2$ and leaves every other $h_j$ alone. Read backward, this says that the final $h_i$ is the expected starting value of $h$ at the endpoint of a random walker that starts at $i$ and steps to a random neighbor each time it meets a swap at its current site. From a sorted deck the heights are of order $n$, and the deck cannot be close to uniform until they have dropped to order $\sqrt n$, the size of their fluctuations. So the heights must shrink by a factor of about $n^{-1/2}$.

Suppose bond $i$ is used about $a(i/n)\,n^2\log n$ times. Take a positive profile $f$ on $[0,1]$ that vanishes at both ends, with curvature $t=-f''/2$. A step of the walker from near $x$ multiplies $n^2f$ by about $1-t(x)/(n^2f(x))$ on average. If the swaps came in random order, a walker near $x$ would step about $a(x)\,n^2\log n$ times. A well-ordered network does twice as well. In an alternating sweep the walker steps at bond $i$ and lands on a neighbor whose bond is used in the very next layer, so it moves in every layer although each bond is active in only every other layer. Lemma~\ref{lem:energy} shows that, on a weighted average, no network beats this factor of two. It is the same doubling as in the Young-Varga relation, where one Gauss-Seidel sweep squares the eigenvalue of one Jacobi step \cite{young,varga}. With the factor of two, $f$ shrinks by $n^{-1/2}$ when
\[
 2a(x)\,n^2\log n\cdot\frac{t(x)}{n^2f(x)}=\frac12\log n,
\]
that is, when $a=f/(4t)$. Each layer is a matching, so a stretch of bonds is active in at most about half of the layers, which forces $a\le D/2$. The best profile keeps $t=1$ where this cap is not reached, so $a=f/4$ there, and raises the curvature to $t=f/(2D)$ where $a=D/2$. Solving $-f''/2=t$ gives a parabola near the ends joined to a cosine arch in the middle, and integrating $a$ gives \eqref{eq:front}.

Section~\ref{sec:obstruction} makes the first paragraph rigorous and proves the weighted inequality. Section~\ref{sec:frontier} turns it into the lower curve, and Section~\ref{sec:construct} builds networks that match it. Section~\ref{sec:rigidity} shows that optimal networks must use the bonds with the frequencies $a$. Sections~\ref{sec:fixed-sweeps} and~\ref{sec:checkerboard} treat repeated sweeps and the checkerboard at finite $n$.

\section{Heights, a backward walker, and a lower bound for every network}\label{sec:obstruction}

\subsection{Heights and the backward walker}\label{sec:walker}
Write a deck as a permutation $\sigma$, where $\sigma(j)$ is the label of the card at position $j$. Fix a threshold $k\in\{1,\dots,n-1\}$, call a card low if its label is at most $k$, and let $\eta_j=\one_{\{\sigma(j)\le k\}}$. For $0\le i\le n$ the \emph{height}\looseness=-1
\[
H_i^k(\sigma)=\sum_{j=1}^i\eta_j-\frac{ik}{n}
\]
is the number of low cards among the first $i$ positions minus its mean under the uniform distribution $\mu$. In particular $H_0^k=H_n^k=0$. The low positions form an exclusion process, and $H^k$ is its height function. A fair swap at bond $i$ does not change $H_j^k$ for $j\ne i$. After it, the first $i$ positions hold the old card at $i$ or the old card at $i+1$ with probability $1/2$ each. Since $H_{i+1}^k-H_{i-1}^k=\eta_i+\eta_{i+1}-2k/n$, the new height $H_i'$ satisfies
\begin{align*}
 \E\bigl[H_i'\,\big|\,\sigma\bigr]
 &=H_{i-1}^k+\frac{\eta_i+\eta_{i+1}}2-\frac kn\\
 &=\frac{H_{i-1}^k+H_{i+1}^k}2 .
\end{align*}
So the mean heights $h_i=\E[H_i^k]$ follow a simple rule. A swap at bond $i$ replaces $h_i$ by $(h_{i-1}+h_{i+1})/2$ and leaves every other $h_j$ unchanged.

This rule has a random walk representation that we use throughout. Start a walker at a site $i\in\{0,\dots,n\}$ and read the layers from last to first. Whenever the current layer contains the bond whose index equals the walker's position, the walker moves to one of the two neighboring sites with probability $1/2$ each. Sites $0$ and $n$ carry no bond, so a walker that reaches them stays there. If $Y$ is its final position and $h^{\rm start}$, $h^{\rm end}$ are the mean height profiles before and after the network, induction on the number of layers gives
\begin{equation}\label{eq:walker}
 h_i^{\rm end}=\E_i\bigl[h^{\rm start}_{Y}\bigr].
\end{equation}
Particularly, $h^{\rm end}$ depends linearly and positively on $h^{\rm start}$, and is the height version of the classical fact that a particle of the symmetric exclusion process,  on average, moves like a single random walk.\looseness=-1

\subsection{Linear statistics}
We compare laws through linear statistics $F=\sum_jc_j\eta_j$ of the low positions. This is Wilson's method \cite{wilson} with a sub-Gaussian tail bound in place of a variance bound, which lets the accuracy tend to zero.

\begin{lemma}\label{lem:linear}
Let $\nu$ be the law of the deck after a network started from a fixed deck, and let $F=\sum_jc_j\eta_j$ with $0\le c_j\le C$. If $d_\TV(\nu,\mu)\le\varepsilon\le1-\eta$, then
\[
 \bigl|\E_\nu F-\E_\mu F\bigr|\le C_\eta\,C\,\varepsilon\sqrt{n\log(2/\varepsilon)},
\]
where $C_\eta$ depends only on $\eta$.
\end{lemma}

\begin{proof}
Under $\nu$ the indicators satisfy
\begin{equation}\label{eq:cyl}
 \E\prod_{i\in I}\eta_i\le\prod_{i\in I}\E\eta_i
\end{equation}
for every set $I$ of positions. The generating polynomial of a deterministic set of occupied positions is a monomial, hence real stable. Each fair swap partially symmetrizes the law, which preserves stability by Theorem~4.20 of Borcea, Br\"and\'en and Liggett, and their Theorem~4.9 gives negative association, which implies \eqref{eq:cyl} \cite{bbl}. The same holds for the holes $1-\eta_i$. Under $\mu$ both statements hold because sampling without replacement is negatively associated \cite{joag-dev}.

For $\lambda\ge0$, expanding $e^{\lambda F}=\prod_i(1+(e^{\lambda c_i}-1)\eta_i)$ gives a combination of products of the $\eta_i$ with nonnegative coefficients. So by \eqref{eq:cyl}, $\E e^{\lambda F}$ is at most the same quantity for independent Bernoulli variables with the same means, and Hoeffding's lemma \cite[Section~4, Lemma~1]{hoeffding} bounds its centered version by $\exp(\lambda^2C^2n/8)$. Optimizing over $\lambda$, and using the holes for the lower tail, we get under both laws
\[
 \Pr\bigl[|F-\E F|>u\bigr]\le2\exp\Bigl(-\frac{2u^2}{C^2n}\Bigr).
\]
Now take a maximal coupling of $\nu$ and $\mu$, let $F_1$ and $F_2$ be the two values of $F$, let $E$ be the event that the decks differ, and let $q=\Pr[E]\le\varepsilon$ and $M=|\E F_1-\E F_2|$. Since $F_1=F_2$ off $E$, writing $F_1-F_2$ as $(F_1-\E F_1)-(F_2-\E F_2)+(\E F_1-\E F_2)$ shows that $(1-q)M$ is at most $\E[|F_1-\E F_1|\one_E]+\E[|F_2-\E F_2|\one_E]$. Let $u_0=C\sqrt{(n/2)\log(2/q)}$, so that $2e^{-2u_0^2/(C^2n)}=q$. With the Gaussian tail estimate $\int_{u_0}^\infty e^{-\beta u^2}du\le e^{-\beta u_0^2}/(2\beta u_0)$, each of the two expectations is at most
\begin{align*}
 \int_0^\infty\min\Bigl\{q,\,2e^{-2u^2/(C^2n)}\Bigr\}\,du
 &\le qu_0+\int_{u_0}^\infty2e^{-2u^2/(C^2n)}\,du\\
 &\le qu_0+\frac{qC^2n}{4u_0}\\
 &\le C'q\sqrt{n\log(2/q)},
\end{align*}
with $C'$ proportional to $C$. Since $1-q\ge\eta$ and $q\sqrt{\log(2/q)}$ increases in $q$, the lemma follows.
\end{proof}

\subsection{The weighted inequality}
Choose weights $w_0=w_n=0$ and $w_i>0$ for $1\le i\le n-1$, and let
\[
 t_i=w_i-\frac{w_{i-1}+w_{i+1}}2
\]
be their discrete curvature. We assume $0<t_i<w_i$ at interior sites, which holds for all weights used below once $n$ is large. Let $v_i=\sqrt{w_i(w_i-t_i)}$, the geometric mean of $w_i$ and the neighbor average $w_i-t_i$, and $B=\sum_it_iv_i$. Let $N_i$ be the number of swaps at bond $i$ and $r_i=\min(i,n-i)$.

\begin{lemma}\label{lem:energy}
Suppose that, uniformly in $n$, the weights satisfy $w_i\asymp n r_i$, $\max_i t_i=O(1)$ and $B\asymp n^3$. If a network brings the deck within total variation distance $\varepsilon\le1-\eta$ of uniform, then
\begin{equation}\label{eq:energy}
 X:=\sum_{i=1}^{n-1}N_i t_i^2\ \ge\ \frac{B}{4}\Bigl(\log\frac n{\varepsilon^2}-\log\log\frac2\varepsilon-O(1)\Bigr),
\end{equation}
where the $O(1)$ depends only on $\eta$ and the constants in the hypotheses. In particular $X\ge(1-o(1))\,BW_n/4$ when $\varepsilon=\varepsilon_n$.
\end{lemma}

The last claim holds because $W_n\ge\log n$ and $\log\log(2/\varepsilon_n)=O(\log W_n)$. The quantity $X$ counts swaps weighted by the squared curvature at their bonds. For $w_i=i(n-i)$ the curvature is identically one and $X$ is the size.

\begin{proof}
We write the mean heights, divided by $w$, as expectations over a reweighted backward walker and bound them below by Jensen's inequality. This produces an expected cost $\ell$ collected by the walker, which we then control by an energy argument. Finally we test the deck with a linear statistic.

\emph{Step 1. A reweighted walker.} For interior sites let $P_{ij}=w_j\one_{\{|i-j|=1\}}/(2(w_i-t_i))$. Since $w_{i-1}+w_{i+1}=2(w_i-t_i)$ and $w_0=w_n=0$, the rows of $P$ sum to one, so $P$ is a nearest-neighbor random walk on $\{1,\dots,n-1\}$, the Doob transform of the simple walk by $w$. Let $\rho_i=1-t_i/w_i\in(0,1)$. If $u_i=h_i/w_i$, a swap at bond $i$ changes $u_i$ to
\[
 \frac{w_{i-1}u_{i-1}+w_{i+1}u_{i+1}}{2w_i}=\frac{w_i-t_i}{w_i}\sum_jP_{ij}u_j=\rho_i(Pu)_i .
\]
So $u$ is carried by $P$ with an extra factor $\rho$ at each step. Reading the network backward as before, but letting the walker $\tilde Y$ jump according to $P$, we get
\begin{equation}\label{eq:u-walker}
 u_i^{\rm end}=\E_i\Bigl[u^{\rm start}_{\tilde Y}\prod_{\text{jumps}}\rho\Bigr],
\end{equation}
with $\rho$ evaluated at the site each jump starts from. Let $z_i=-\log\rho_i$ and $g_i=t_i/v_i$. Since $t_i/w_i=1-\rho_i$ and $v_i=w_i\sqrt{\rho_i}$,
\[
 g_i=\frac{1-\rho_i}{\sqrt{\rho_i}}=e^{z_i/2}-e^{-z_i/2}=2\sinh(z_i/2)\ge z_i .
\]
Think of $g_i$ as a cost paid at each jump from $i$, and let $\ell_i=\E_i[\sum_{\text{jumps}}g]$ be the expected total cost. By Jensen's inequality,
\begin{align}
 \E_i\Bigl[\prod_{\text{jumps}}\rho\Bigr]
 &=\E_i\Bigl[\exp\Bigl(-\sum_{\text{jumps}}z\Bigr)\Bigr]\notag\\
 &\ge\exp\Bigl(-\E_i\Bigl[\sum_{\text{jumps}}z\Bigr]\Bigr)\notag\\
 &\ge e^{-\ell_i}.\label{eq:jensen}
\end{align}
The cost can also be computed forward in time. It starts at $\ell\equiv0$, and a swap at bond $i$ changes $\ell_i$ to $g_i+(P\ell)_i$. Write $\Delta=g_i+(P\ell)_i-\ell_i$ for this increase.

\emph{Step 2. An energy estimate.} Since $v_i^2P_{ij}=w_iw_j/2$ is symmetric, $P$ is reversible with respect to $v^2$. Let $\cE(\phi)=\frac12\sum_{i,j}v_i^2P_{ij}(\phi_i-\phi_j)^2=\sum_iv_i^2\phi_i(\phi_i-(P\phi)_i)$ be its Dirichlet form. When $\ell_i$ increases by $\Delta$, the cross terms change by $-2v_i^2\Delta(P\ell)_i$ because $P_{ii}=0$, so
\begin{align*}
 \cE(\ell+\Delta e_i)-\cE(\ell)
 &=v_i^2\bigl(2\Delta(\ell_i-(P\ell)_i)+\Delta^2\bigr)\\
 &=v_i^2\bigl(2\Delta(g_i-\Delta)+\Delta^2\bigr)\\
 &=v_i^2\bigl(2g_i\Delta-\Delta^2\bigr).
\end{align*}
The form starts at zero and is never negative. Adding up over all swaps and using $v_i^2g_i=t_iv_i$ gives
\[
 \sum_{\text{swaps}}v_i^2\Delta^2\le2Q,\qquad\text{where }Q=\sum_{\text{swaps}}t_iv_i\Delta=\sum_it_iv_i\ell_i
\]
and $i$ denotes the bond of each swap. Since $X=\sum_{\text{swaps}}t_i^2$, the Cauchy-Schwarz inequality gives
\begin{align*}
 Q&=\sum_{\text{swaps}}t_i\cdot v_i\Delta\\
 &\le\Bigl(\sum_{\text{swaps}}t_i^2\Bigr)^{1/2}\Bigl(\sum_{\text{swaps}}v_i^2\Delta^2\Bigr)^{1/2}\\
 &\le\sqrt X\,\sqrt{2Q},
\end{align*}
and so $Q\le2X$.

\emph{Step 3. A test statistic.} Start from the identity with $k=\lfloor n/2\rfloor$. Then $H_i^k(\id)$ equals $i(n-k)/n$ for $i\le k$ and $k(n-i)/n$ for $i\ge k$, which is at least $r_i/3$ in both cases. As $w_i\le C_0nr_i$, the starting profile has $u^{\rm start}\ge c'/n$ with $c'=1/(3C_0)$, and by \eqref{eq:u-walker} and \eqref{eq:jensen}, $h_i^{\rm end}\ge(c'/n)\,w_ie^{-\ell_i}$. Let $\omega_i=t_iv_i/B$, which sum to one, and
\[
 F=n^2\sum_i\frac{\omega_i}{w_i}H_i^k .
\]
Up to a constant, $F=\sum_jc_j\eta_j$ with $c_j=n^2\sum_{i\ge j}\omega_i/w_i$, and since $v_i\le w_i$ these coefficients lie between $0$ and $(n^2/B)\sum_it_i=O(1)$. Under $\mu$ the mean of $F$ is zero, and at the end of the network Jensen's inequality for the weights $\omega$ gives
\begin{align*}
 \E F
 &=n^2\sum_i\frac{\omega_i}{w_i}h_i^{\rm end}\\
 &\ge c'n\sum_i\omega_ie^{-\ell_i}\\
 &\ge c'n\exp\Bigl(-\sum_i\omega_i\ell_i\Bigr)=c'n\,e^{-Q/B}.
\end{align*}
Lemma~\ref{lem:linear} bounds this by $C\varepsilon\sqrt{n\log(2/\varepsilon)}$. Taking logarithms and using $Q\le2X$,
\begin{align*}
 \frac{2X}B\ge\frac QB
 &\ge\log n-\frac12\log n-\log\varepsilon-\frac12\log\log\frac2\varepsilon-O(1)\\
 &=\frac12\Bigl(\log\frac n{\varepsilon^2}-\log\log\frac2\varepsilon\Bigr)-O(1),
\end{align*}
which is \eqref{eq:energy}.
\end{proof}

\begin{remark}
Near equality in both the energy estimate and Cauchy-Schwarz gives $v_i\Delta\approx2t_i$, that is, $\Delta\approx2g_i$. Section~\ref{sec:rigidity} shows that near optimal networks do have this on average over their swaps. So each swap raises the expected cost by about twice the cost of one jump. This is the factor of two from Section~\ref{sec:heuristic}, where the walker catches the swaps of two neighboring bonds in a row.
\end{remark}

\section{The lower curve}\label{sec:frontier}

\subsection{Layers are matchings}
Let $q$ be a nonnegative Lipschitz function on $[0,1]$. Every layer $I$ satisfies
\begin{equation}\label{eq:match}
 \sum_{i\in I}q(i/n)\le\frac n2\int_0^1q(x)\,dx+O_q(1).
\end{equation}
To see this, group the bonds into pairs $\{2j-1,2j\}$. They share position $2j$, so a layer contains at most one bond from each pair, and the larger of the two values of $q$ exceeds their average by at most $\mathrm{Lip}(q)/(2n)$. With at most one bond left over,
\begin{align*}
 \sum_{i\in I}q(i/n)
 &\le\frac12\sum_{i=1}^{n-1}q(i/n)+\frac n2\cdot\frac{\mathrm{Lip}(q)}{2n}+\max q\\
 &=\frac n2\int_0^1q(x)\,dx+O_q(1).
\end{align*}

\subsection{The least depth}
Take $w_i=n^2\sin(\pi i/n)$ and $c=\cos(\pi/n)$. The sine addition formula gives $w_{i-1}+w_{i+1}=2cw_i$, so $t_i=(1-c)w_i$, and then $v_i=\sqrt c\,w_i$ and $B=(1-c)\sqrt c\sum_iw_i^2$. These weights satisfy the hypotheses of Lemma~\ref{lem:energy}, as $1-c\sim\pi^2/(2n^2)$. Let $T=\sum_it_i^2=(1-c)^2\sum_iw_i^2$. Since $t_i^2$ is a Lipschitz function of $i/n$ with a constant independent of $n$, the argument for \eqref{eq:match} shows that each layer adds at most $T/2+O(1)$ to $X$, so $X\le d_n(T/2+O(1))$. As $T\asymp n$, Lemma~\ref{lem:energy} gives
\begin{align*}
 d_n&\ge(1-o(1))\,\frac{B}{2T}\,W_n\\
 &=(1-o(1))\,\frac{\sqrt c}{2(1-c)}\,W_n\\
 &=(D_0-o(1))\,n^2W_n .
\end{align*}

\subsection{The size at every depth}\label{sec:intermediate}
Fix $D_0<D\le D_1$. We look for a symmetric positive arch $f$ on $[0,1]$ with $f(0)=f(1)=0$ whose curvature $t=-f''/2$ satisfies
\begin{equation}\label{eq:profile}
 t=\max\Bigl\{1,\frac f{2D}\Bigr\},
\end{equation}
and we define the \emph{bond profile} $a=f/(4t)$. Where $f\le2D$ we have $t=1$ and $a=f/4\le D/2$, and elsewhere $t=f/(2D)$ and $a=D/2$. So $a=\min\{f/4,D/2\}$. Below, $t$ without a subscript always means this continuous curvature.

At $D=D_1$ the parabola $f(x)=x(1-x)$ works, with $t\equiv1$. For $D_0<D<D_1$, let $y$ solve \eqref{eq:y}, let $b=\sqrt D\,y$ and $\theta=(1/2-b)/\sqrt D$, and define $f$ on $[0,1/2]$ by
\[
 f(x)=
 \begin{cases}
 (b+2D/b)\,x-x^2, & 0\le x\le b,\\[2pt]
 2D\cos\bigl((1/2-x)/\sqrt D\bigr)/\cos\theta, & b\le x\le1/2,
 \end{cases}
\]
and on $[1/2,1]$ by $f(1-x)=f(x)$. The outer piece is a parabola with curvature one and the inner piece is a cosine arch with $f''=-f/D$, as predicted in Section~\ref{sec:heuristic}.

Both pieces equal $2D$ at $x=b$, and their slopes there are $2D/b-b$ and $2\sqrt D\tan\theta$. Dividing by $\sqrt D$ and writing $b=\sqrt Dy$, the slopes agree exactly when
\begin{align*}
 \frac{2D}b-b&=2\sqrt D\tan\theta,\\
 \frac2y-y&=2\tan\theta,\\
 \theta&=\arctan\Bigl(\frac1y-\frac y2\Bigr).
\end{align*}
As $\theta=1/(2\sqrt D)-y$ by definition, this is \eqref{eq:y}. Let $\varphi(y)=y+\arctan(1/y-y/2)$. Using $1+(1/y-y/2)^2=(4+y^4)/(4y^2)$,
\begin{align*}
 \varphi'(y)
 &=1-\Bigl(\frac1{y^2}+\frac12\Bigr)\frac{4y^2}{4+y^4}\\
 &=1-\frac{2(2+y^2)}{4+y^4}\\
 &=\frac{y^2(y^2-2)}{4+y^4},
\end{align*}
which is negative on $(0,\sqrt2)$. So $\varphi$ decreases from $\pi/2$ to $\sqrt2$, and since $1/(2\sqrt{D_0})=\pi/2$ and $1/(2\sqrt{D_1})=\sqrt2$, equation \eqref{eq:y} has exactly one solution, with $0<\theta<\pi/2$. Both second derivatives equal $-2$ at $b$, so $f$ is twice continuously differentiable and $t$ is Lipschitz. The outer piece increases to $2D$ and the inner piece stays above $2D$, which gives \eqref{eq:profile}. Also $f(x)\asymp_D\min(x,1-x)$. By symmetry,
\begin{align*}
 \int_0^1a(x)\,dx
 &=2\int_0^b\frac{f(x)}4\,dx+2\int_b^{1/2}\frac D2\,dx\\
 &=\frac12\Bigl[\Bigl(b+\frac{2D}b\Bigr)\frac{b^2}2-\frac{b^3}3\Bigr]+D\Bigl(\frac12-b\Bigr)\\
 &=\frac{b^3}{12}+\frac{Db}2+\frac D2-Db\\
 &=\frac{D(1-b)}2+\frac{b^3}{12}.
\end{align*}
At $D=D_1$ we have $y=\sqrt2$ and $b=1/2$, and this equals $1/32+1/96=1/24$.

Now take $w_i=n^2f(i/n)$. For the parabola this is $w_i=i(n-i)$. Taylor's formula with integral remainder gives
\[
 t_i=-\frac{n^2}2\Bigl(f\bigl(\tfrac{i+1}n\bigr)-2f\bigl(\tfrac in\bigr)+f\bigl(\tfrac{i-1}n\bigr)\Bigr)=\int_{-1}^1(1-|s|)\,t\bigl(\tfrac{i+s}n\bigr)\,ds,
\]
an average of $t$ with a triangular weight of mass one. So $t_i\ge1$ and $t_i=t(i/n)+O_D(1/n)$, with $t_i=1$ exactly for the parabola. As $w_i\ge c_Dn$ at interior sites, $v_i=w_i+O_D(1)$, and comparing a Riemann sum with its integral,
\begin{align*}
 B&=\sum_it_iw_i+O_D(n)\\
 &=n^2\sum_i\bigl(t(i/n)+O_D(1/n)\bigr)f(i/n)+O_D(n)\\
 &=n^3\int_0^1tf\,dx+O_D(n^2).
\end{align*}
To bring in the size, subtract one from the weight of every swap, so that $X=m_n+\sum_iN_i(t_i^2-1)$. The second sum adds up $t_i^2-1=q(i/n)+O_D(1/n)$ over the bonds of each layer, where $q=t^2-1\ge0$ is Lipschitz, so by \eqref{eq:match} each layer contributes at most $(n/2)\int q+O_D(1)$. With Lemma~\ref{lem:energy},
\[
 m_n\ge(1-o(1))\,\frac B4\,W_n-d_n\Bigl(\frac n2\int_0^1(t^2-1)\,dx+O_D(1)\Bigr).
\]
For networks with $d_n\le(D+o(1))\,n^2W_n$, dividing by $n^3W_n$ yields
\begin{equation}\label{eq:dual}
 \liminf_{n\to\infty}\frac{m_n}{n^3W_n}\ge\frac14\int_0^1tf\,dx-\frac D2\int_0^1(t^2-1)\,dx=\int_0^1a\,dx .
\end{equation}
The equality holds pointwise. Since $tf/4=at^2$, the integrand is $at^2-(D/2)(t^2-1)$, which equals $a$ where $t=1$ and equals $D/2=a$ where $t>1$. This proves $S\ge S_*(D)$ for $D_0<D\le D_1$. For the parabola the depth term vanishes, so $m_n\ge(1/24-o(1))\,n^3W_n$ for every network, whatever its depth. As $D\downarrow D_0$ we have $b\downarrow0$ and the bound tends to $D_0/2=1/(2\pi^2)$. A family of normalized depth $D_0+o(1)$ also has normalized depth at most $D+o(1)$ for every $D>D_0$, so letting $D\downarrow D_0$ proves the size bound at the depth-optimal end.

\begin{remark}
The curve is strictly decreasing on $[D_0,D_1]$. If $D_0\le D'<D<D_1$, the inequality in \eqref{eq:dual} also holds with the depth $D'$ and the same $f$ and $t$, so $S_*(D')\ge S_*(D)+\frac{D-D'}2\int_0^1(t^2-1)\,dx>S_*(D)$, because $t>1$ on $(b,1-b)$. For $D'<D_1$, take any $D\in(D',D_1)$ and use the size lower bound $S_*(D)\ge S_*(D_1)$.
\end{remark}

\section{Networks that attain the bound}\label{sec:construct}

The main part of each network, the middle network, drives all mean heights down to order $\varepsilon_n\sqrt n/(\log n)^{12}$. Short phases of sweeps inside blocks at both ends turn this into a TV bound.

\subsection{The middle network}
Fix $D_0<D\le D_1$, let $f$, $t$, $a$ be as in Section~\ref{sec:intermediate}, and let $p=2a/D$, a symmetric, unimodal, Lipschitz function with values in $[0,1]$. Let $J=\lfloor n^{1/3}\rfloor$. A \emph{sweep} on a set $I$ of bonds is an odd layer made of the odd bonds in $I$ followed by an even layer made of the even bonds in $I$. One period of the middle network consists of four full sweeps followed by a sweep on $I_r=\{i:p(i/n)\ge r/J\}$ for $r=1,2,\dots,J$. Each $I_r$ is an interval centered at $n/2$, and $I_1\supseteq I_2\supseteq\dots\supseteq I_J$. A period has $\tau=2(J+4)$ layers, some possibly empty, and since bond $i$ lies in exactly $\lfloor Jp(i/n)\rfloor$ of the sets $I_r$, it uses
\begin{equation}\label{eq:cost}
 4(n-1)+\sum_{i=1}^{n-1}\lfloor Jp(i/n)\rfloor=Jn\int_0^1p(x)\,dx+O_D(n+J)
\end{equation}
swaps. Let $\cQ$ be the operator of one period on mean height profiles, so that $(\cQ h)_i=\E_i[h_Y]$ for the backward walker run through one period. A step from $j$ changes $w=n^2f$ by $-t_j$ on average, since $(w_{j-1}+w_{j+1})/2=w_j-t_j$. So $w_i-(\cQ w)_i$ is the expected total curvature collected by the walker, with $t$ taken at the site each jump starts from.

\begin{lemma}\label{lem:period}
For all sufficiently large $n$, $\cQ w\le(1-J/(Dn^2))\,w$ coordinatewise.
\end{lemma}

\begin{proof}
We need the walker from $i$ to collect at least $Jf(i/n)/D$. Since $p=2a/D$ and $a=f/(4t)$, this target is
\[
 \frac{Jf(i/n)}D=\frac{4J}D\cdot a(i/n)\,t(i/n)=2J\,p(i/n)\,t(i/n).
\] Suppose first that $r_i>\tau$. In one period the walker stays in $[i-\tau,i+\tau]$ and is never absorbed. Because the active sets are nested, the sweeps whose active interval contains $[i-\tau,i+\tau]$ are consecutive in either reading direction, and there are at least
\[
 s=4+\Bigl\lfloor J\min_{|j-i|\le\tau}p(j/n)\Bigr\rfloor\ge Jp(i/n)+3-O_D(J\tau/n)
\]
of them. In this run the layers alternate between all odd and all even bonds of the interval. A walker at $j$ is active exactly when the parity of $j$ matches the layer, and each jump flips its parity, so after its first jump it is active in every layer of the run. It therefore makes at least $2s-1$ jumps, each collecting at least $t(i/n)-O_D(\tau/n)$. Since $t\ge1$, $p\le1$ and $J\tau/n=o(1)$, the walker collects at least
\[
 \bigl(2Jp(i/n)+5-o(1)\bigr)\bigl(t(i/n)-O_D(\tau/n)\bigr)\ge2Jp(i/n)\,t(i/n)+5-o(1),
\]
which exceeds the target for large $n$, and further jumps only add. If instead $r_i\le\tau$, the target is $O_D(J\tau/n)=o(1)$, because $f(x)\asymp_D\min(x,1-x)$. The full sweeps force a jump unless the walker was already absorbed, which itself needs a jump, and every jump collects at least one.
\end{proof}

Repeat the period $R=\lceil(Dn^2/(2J))(W_n+24\log\log n)\rceil$ times. Every starting height satisfies $H_i^k\le r_i\le C_Dw_i/n$, so by positivity and Lemma~\ref{lem:period} the final mean heights satisfy
\begin{align*}
 h^{\rm end}
 &\le\frac{C_D}n\Bigl(1-\frac J{Dn^2}\Bigr)^Rw\le\frac{C_D}n\exp\Bigl(-\frac{RJ}{Dn^2}\Bigr)w\\
 &\le\frac{C_D}n\cdot\frac{\varepsilon_n}{\sqrt n\,(\log n)^{12}}\,w\le C_D\,\frac{\varepsilon_n\sqrt n}{(\log n)^{12}},
\end{align*}
using $e^{-W_n/2}=\varepsilon_n/\sqrt n$ and $w\le n^2\max f$. Since $J\to\infty$ and $\log\log n=o(W_n)$, by \eqref{eq:cost} the size is
\[
 (1+o(1))\,\frac{Dn^2W_n}{2J}\cdot Jn\int_0^1p\,dx=(1+o(1))\int_0^1a\,dx\cdot n^3W_n,
\]
and the depth is $R\tau=(D+o(1))\,n^2W_n$.

At $D=D_0$ we use the \emph{checkerboard}, which alternates full odd and full even layers. Let $s_i=\sin(\pi i/n)$ and $c=\cos(\pi/n)$, so that $(s_{i-1}+s_{i+1})/2=cs_i$. A full layer of one parity multiplies $s$ by $c$ on that parity, and by induction, after $j\ge1$ layers the mean height operator sends $s_i$ to
\begin{equation}\label{eq:parity}
 c^js_i\ \text{on the parity updated last, and to}\ c^{j-1}s_i\ \text{on the other parity}.
\end{equation}
Take $d=\lceil D_0n^2(W_n+24\log\log n)\rceil$ layers. Starting heights are at most $r_i\le(n/2)s_i$, and $\cos x\le e^{-x^2/2}$, so the final mean heights are at most
\begin{align*}
 \frac n2\,c^{d-1}
 &\le\frac n2\exp\Bigl(-\frac{(d-1)\pi^2}{2n^2}\Bigr)\\
 &\le\frac n2\exp\Bigl(-\frac{W_n}2-12\log\log n+o(1)\Bigr)\\
 &\le C\,\frac{\varepsilon_n\sqrt n}{(\log n)^{12}} .
\end{align*} Each layer has at most $n/2$ swaps, so the size is at most $nd/2=(1/(2\pi^2)+o(1))\,n^3W_n$.

\subsection{Block randomization and the permutation skeleton}\label{sec:static-skeleton}
To pass from mean heights to the whole deck we follow the skeleton method of \cite[Sections~3 and 5]{lacoin}, keeping track of how the bounds depend on the number of blocks. For a deck $\sigma$ let $R_\sigma(x,y)=\#\{i\le x:\sigma(i)\le y\}$ and $H_\sigma(x,y)=R_\sigma(x,y)-xy/n=H_x^y(\sigma)$. Order decks by all their rank counts, so that the identity is the largest deck. Fix $2\le K\le\sqrt n$, let $b_a=\lceil an/K\rceil$ for $0\le a\le K$, cut both positions and labels into the blocks $I_a=(b_{a-1},b_a]\cap\mathbb Z$, and let $m=\lceil n/K\rceil$. The \emph{skeleton} of a deck is the integer vector $U(\sigma)=(R_\sigma(b_a,b_b))_{1\le a,b<K}$.

\begin{lemma}\label{lem:static-skeleton-network}
Let $\cN$ be a network of fair adjacent swaps, let $\sigma_\cN$ be its output from the identity, and let $h(\cN)=\max_{1\le a,b<K}\E[H_{\sigma_\cN}(b_a,b_b)]$. Before and after $\cN$, run $L$ sweeps inside every block, never using a bond between two blocks, and call the result $\cN'$. Then
\begin{equation}
 \sup_{\sigma\in S_n}\|\delta_\sigma \cN'-\mu\|_{\TV}
 \le 2K m^3e^{-\pi^2 L/(2m^2)}+C\,\frac{K(K-1)^2}{\sqrt n}\,h(\cN)
 \label{eq:static-skeleton-bound}
\end{equation}
with an absolute constant $C$. Each block phase uses $(n-K)L$ swaps and at most $2L$ layers.
\end{lemma}

\begin{proof}
\emph{Monotone coupling.} A fair swap can be carried out by flipping a fair coin and placing the two cards in increasing or decreasing order of label accordingly. Using the same coins for all starting decks couples them in an order-preserving way. If the swap acts at bond $x$ and $u=R(x-1,y)$, $v=R(x+1,y)$, the two possible new values of $R(x,y)$ are $\min(u+1,v)$ and $\max(u,v-1)$. Both are nondecreasing in $u$ and $v$, and in each of the cases $v-u\in\{0,1,2\}$ their average is $(u+v)/2$.

\emph{The block phases.} Take an interval of $s\ge2$ positions holding a fixed set of $s$ labels, relabeled $1,\dots,s$, and run all its decks with the same sorting coins. For $1\le y<s$ let $d_i$ be the expected difference between the rank counts at $i$ of the largest and the smallest deck. Then $d_0=d_s=0$, a swap at $i$ replaces $d_i$ by $(d_{i-1}+d_{i+1})/2$, and at the start $d_i\le\min(i,s-i)\le(s/2)\sin(\pi i/s)$. If $d_i\le A\sin(\pi i/s)$ at the start of a sweep, every update keeps $d_i\le A\cos(\pi/s)\sin(\pi i/s)$, in any order. If the extreme decks still differ after $L$ sweeps, some rank count differs by at least one, and summing over the fewer than $s^2$ pairs $(i,y)$ with $\cos x\le e^{-x^2/2}$ gives
\[
 \Pr[\text{the extreme decks differ}]\le s^2\cdot\frac s2\cos(\pi/s)^L\le s^3e^{-\pi^2L/(2s^2)}.
\]
Every deck, including a uniform one, lies between the extremes, so the block ends within this distance of uniform from any start. Let $G=\prod_aS_{I_a}$ and let $\cB$ shuffle the positions inside every block uniformly. By independence of the blocks and a union bound, each block phase is within $Km^3e^{-\pi^2L/(2m^2)}$ of $\cB$ from every deck, and replacing both phases by $\cB$ costs at most twice this. A sweep uses $\sum_a(|I_a|-1)=n-K$ swaps in two layers.

\emph{Reduction to the skeleton.} Every kernel here is right multiplication by a random permutation independent of the deck, so we may start from the identity. Let $\nu=\delta_\id\cB\cN\cB$. The first $\cB$ makes $\nu$ invariant under left multiplication by $G$ and the last under right multiplication. The double cosets of $G$ are indexed by the tables $N_{ab}=\#\{i\in I_a:\sigma(i)\in I_b\}$, which correspond to skeletons through cumulative sums. As $\nu$ and $\mu$ are uniform on every double coset,
\begin{equation}
 \|\nu-\mu\|_{\TV}=\|\mathcal L_\nu(U)-\mathcal L_\mu(U)\|_{\TV} .
 \label{eq:static-skeleton-fibers}
\end{equation}
The point mass at the identity has an increasing density with respect to $\mu$. Fair swaps and $\cB$ are self-adjoint for $\mu$ and preserve increasing functions \cite[Lemmas~A.2 and A.3]{lacoin}, so $\nu$ has an increasing density, and by \cite[Proposition~3.8(iii)]{lacoin} so does the law of $U$ under $\nu$ with respect to its law $\pi$ under $\mu$. Let $S(U)=\sum_{a,b<K}U_{ab}$. The deck after the first $\cB$ lies below the identity and the last $\cB$ does not change $U$, so by the monotone coupling
\begin{equation}\label{eq:excess}
 \E_\nu S-\E_\mu S=\sum_{a,b<K}\E_\nu H_\sigma(b_a,b_b)\le (K-1)^2 h(\cN).
\end{equation}

\emph{Shifting the equilibrium skeleton.} Let $U_0\sim\pi$ and let $r\ge1$ be an integer. Adding $r$ to every coordinate of $U_0$ adds $r$ to the corner cells $N_{11}$ and $N_{KK}$, subtracts $r$ from $N_{1K}$ and $N_{K1}$, and changes nothing else. Under $\mu$ a table has mass proportional to $\prod_{a,b}(N_{ab}!)^{-1}$. So given all noncorner cells, the corner table has fixed margins $R_1,R_2,C_1,C_2$ and total $M$, and $Z=N_{11}$ is hypergeometric,
\begin{equation}
 \Pr\bigl[Z=z\big|\text{noncorner cells}\bigr]=\binom{C_1}{z}\binom{M-C_1}{R_1-z}\bigg/\binom{M}{R_1}.
 \label{eq:static-skeleton-fiber-hg}
\end{equation}
This law is unimodal, so its distance from its shift by one is its largest atom, and its distance from its shift by $r$ is at most $r$ times that. Let $\kappa=n/K^2$. Each corner count is hypergeometric with mean in $[\kappa/4,4\kappa]$ and variance at most its mean, so by Chebyshev's inequality, outside fibers of probability $O(1/\kappa)$, all corner margins lie in $[\kappa/4,16\kappa]$. There the mode is within two of $R_1C_1/M$, and Stirling's formula with Robbins' bounds \cite{robbins}, together with concavity of the binary entropy, bounds the mass of the mode by $C/\sqrt M\le C/\sqrt\kappa$. Hence $\|\mathcal L(U_0+r\one)-\mathcal L(U_0)\|_{\TV}\le Cr/\sqrt\kappa+C/\kappa$, and so there is an absolute $B_0\ge1$ with
\[
 d_{\TV}(U_0,U_0\pm r\one)\le B_0r/\sqrt\kappa\qquad\text{whenever }\kappa\ge1.
\]

\emph{A linear bound.} Let $A$ be an increasing event on skeletons with $0<p=\pi(A)<1$, and let $\Delta_A=\E_\pi[S\,|\,A]-\E_\pi[S\,|\,A^c]$. Uniform permutations are positively associated in the rank count order \cite[Proposition~3.5]{lacoin}, so $\pi(\,\cdot\,|\,A)$ dominates $\pi$, which dominates $\pi(\,\cdot\,|\,A^c)$, and Strassen's theorem gives ordered couplings \cite[Theorem~11]{strassen}. We claim $\Delta_A\ge\sqrt\kappa/(32B_0)$. Suppose $\sqrt\kappa\ge8B_0$ and $p\le1/2$, and let $r=\lfloor\sqrt\kappa/(4B_0)\rfloor\ge\sqrt\kappa/(8B_0)$. Couple $\xi\sim\pi$ and $\zeta\sim\pi(\,\cdot\,|\,A)$ with $\xi\le\zeta$, and let $\hat A$ be the upward closure of $A$ in the integer lattice. If $S(\zeta)-S(\xi)\le r$, then every coordinate of $\zeta-\xi$ is at most $r$, so $\xi+r\one\in\hat A$. By Markov's inequality,
\begin{align*}
 1
 &\le\Pr[\xi+r\one\in\hat A]+\Pr\bigl[S(\zeta)-S(\xi)>r\bigr]\\
 &\le p+\frac{B_0r}{\sqrt\kappa}+\frac{\E_\pi[S\,|\,A]-\E_\pi S}r\\
 &\le p+\frac14+\frac{(1-p)\Delta_A}r,
\end{align*}
so $\Delta_A\ge r(3/4-p)\ge r/4\ge\sqrt\kappa/(32B_0)$. For $p\ge1/2$ the same argument with $A^c$, its downward closure and the shift by $-r$ gives $p\Delta_A\ge r/4$. If $\sqrt\kappa<8B_0$, couple $\pi(\,\cdot\,|\,A^c)$ below $\pi(\,\cdot\,|\,A)$. The supports are disjoint, so the sums differ by at least one and $\Delta_A\ge1$.

Now let $\phi$ be an increasing density on skeletons with respect to $\pi$, let $p_t=\pi(\phi>t)$, and let $\xi,\xi'\sim\pi$ be independent. Using $\phi=\int_0^\infty\one_{\{\phi>t\}}\mathrm dt$, $\Cov_\pi(\one_A,S)=p(1-p)\Delta_A$, and then Jensen's inequality conditional on $\xi$,
\begin{align*}
 \E_{\phi\pi}S-\E_\pi S
 &=\int_0^\infty p_t(1-p_t)\,\Delta_{\{\phi>t\}}\mathrm dt\\
 &\ge\frac{\sqrt\kappa}{32B_0}\int_0^\infty p_t(1-p_t)\,dt=\frac{\sqrt\kappa}{64B_0}\,\E\bigl|\phi(\xi)-\phi(\xi')\bigr|\\
 &\ge\frac{\sqrt\kappa}{64B_0}\,\E\bigl|\phi(\xi)-1\bigr|=\frac{\sqrt\kappa}{32B_0}\,d_{\TV}(\phi\pi,\pi).
\end{align*}
Since $\sqrt\kappa=\sqrt n/K$, applying this to the skeleton density of $\nu$ and using \eqref{eq:excess}, \eqref{eq:static-skeleton-fibers} and the error of the block phases proves the lemma.
\end{proof}

For a single rank count ($K=2$), Lacoin's Lemma~5.4 gives the linear bound in the mean, and his Lemma~5.5 treats several coordinates for fixed $K$ and fixed tolerance. The last display shows how the bound depends on $K$, which we need since $K$ grows with $n$.

\subsection{Completing the proof of Theorem~\ref{th:main}}
Take $K=\lceil\sqrt{\log n}\rceil$ and $L=\lceil(2m^2/\pi^2)\log(2Km^3n/\varepsilon_n)\rceil$. The two block phases then contribute an error of at most $\varepsilon_n/n$, and they use $O(m^2\log(n/\varepsilon_n))=O(n^2W_n/K^2)$ layers and $O(n^3W_n/K^2)$ swaps, which is negligible. The middle network has $h\le C_D\varepsilon_n\sqrt n/(\log n)^{12}$, so the second term in \eqref{eq:static-skeleton-bound} is $O_D(\varepsilon_nK^3/(\log n)^{12})$, and the total distance is below $\varepsilon_n$ for all large $n$. For a fixed accuracy $\varepsilon$, running the construction with $\min\{\varepsilon,1/\log n\}$ in place of $\varepsilon$ changes $W_n$ only by a factor $1+o(1)$ and gives a distance that tends to zero. Together with Section~\ref{sec:frontier}, this proves Theorem~\ref{th:main}.

\section{How often optimal networks use each bond}\label{sec:rigidity}
Let $a_{D_0}\equiv1/(2\pi^2)$, let $a_D$ be the profile $a$ of Section~\ref{sec:intermediate} for $D_0<D<D_1$, and let $a_D(x)=x(1-x)/4$ for $D\ge D_1$.

\begin{theorem}\label{th:rigidity}
Fix $0<\varepsilon<1$ and $D\ge D_0$. If a sequence of networks attains $(D,S_*(D))$ at accuracy $\varepsilon$, its bond counts satisfy
\[
 \frac1n\sum_{i=1}^{n-1}\left|\frac{N_i}{n^2\log n}-a_D(i/n)\right|\longrightarrow0.
\]
At $D_0$ the depth bound alone suffices, and for $D\ge D_1$ the size bound alone suffices.
\end{theorem}

\begin{proof}
Near equality in the energy and Cauchy-Schwarz estimates of Lemma~\ref{lem:energy} pins down how often each bond is used. Let $L_0=(\log n)/2$. Step~3 of that proof and Lemma~\ref{lem:linear} give $\sum_i\omega_ie^{L_0-\ell_i}=O(1)$, and since $x_+\le e^x$, also $\sum_i\omega_i(L_0-\ell_i)_+=O(1)$. Suppose that
\begin{equation}\label{eq:near-opt}
 2X\le(1+o(1))\,BL_0 .
\end{equation}
Since $B(L_0-O(1))\le Q\le2X$ and $|x|=x+2x_-$, we get $\sum_it_iv_i|\ell_i-L_0|=Q-BL_0+O(B)=o(BL_0)$, and expanding the square with the energy estimate of Step~2,
\[
 \sum_{\text{swaps}}(v_i\Delta-2t_i)^2\le2Q-4Q+4X=4X-2Q=o(BL_0).
\]
The increments $\Delta$ at bond $i$ add up to the final $\ell_i$, so $2t_i^2N_i-t_iv_i\ell_i=\sum_{\text{swaps at }i}t_i(2t_i-v_i\Delta)$. By the triangle and Cauchy-Schwarz inequalities,
\begin{align}
 \sum_i\bigl|2t_i^2N_i-L_0t_iv_i\bigr|
 &\le\sum_{\text{swaps}}t_i\,|2t_i-v_i\Delta|+\sum_it_iv_i|\ell_i-L_0|\notag\\
 &\le\Bigl(X\sum_{\text{swaps}}(v_i\Delta-2t_i)^2\Bigr)^{1/2}+o(BL_0)=o(n^3\log n).\label{eq:rigid}
\end{align}

For $D_0<D<D_1$ take the weights of Section~\ref{sec:intermediate}. The bound behind \eqref{eq:dual}, with $m_n\le(S_*(D)+o(1))n^3\log n$ and $d_n\le(D+o(1))n^2\log n$, gives $X\le(\frac14\int tf+o(1))\,n^3\log n$, while $BL_0=(\frac12\int tf+o(1))\,n^3\log n$. This is \eqref{eq:near-opt}. Dividing the terms of \eqref{eq:rigid} by $2t_i^2\ge2$ gives $\sum_i|N_i-L_0v_i/(2t_i)|=o(n^3\log n)$, and $L_0v_i/(2t_i)=n^2\log n\,(f(i/n)/(4t(i/n))+o(1))=n^2\log n\,(a(i/n)+o(1))$ uniformly in $i$. For $D\ge D_1$ the same argument works with the parabola, where $X=m_n$. At $D_0$ use the sine weights with $T=\sum_it_i^2$. Then $B/T=\sqrt c/(1-c)\sim2n^2/\pi^2$, and the depth bound gives $2X\le d_n(T+O(1))\le(1+o(1))BL_0$. The target $L_0v_i/(2t_i)=L_0\sqrt c/(2(1-c))\sim n^2\log n/(2\pi^2)$ is the same for all $i$. On $[\delta,1-\delta]$ the curvature $t_i$ is bounded below, so \eqref{eq:rigid} gives the convergence there, and the remaining bonds have $N_i\le d_n=O(n^2\log n)$ and make up a fraction at most $2\delta+O(1/n)$. Letting $\delta\to0$ finishes the proof.
\end{proof}

\section{Repeating a fixed sweep order}\label{sec:fixed-sweeps}

A \emph{complete sweep} uses every bond once, one at a time. Fix a total order $\prec$ on the bonds, let one sweep use them in increasing $\prec$ order, and repeat it. Let $t_{n,\prec}(\varepsilon)$ be the first number of individual swaps after which the deck is within distance $\varepsilon$ of uniform.

\begin{theorem}\label{th:all-fixed-sweeps}
Uniformly over all orders $\prec$, we have $t_{n,\prec}(\varepsilon_n)=(1+o(1))\,n^3W_n/(2\pi^2)$. In particular every repeated fixed sweep order has cutoff at $n^3\log n/(2\pi^2)$.
\end{theorem}

The left-to-right order gives the single-directional cyclic adjacent transposition shuffle, so Theorem~\ref{th:all-fixed-sweeps} proves the conjecture of Nam and Nestoridi \cite{nam} and shows that the order does not matter to first order. On mean heights, a left-to-right sweep is a Gauss-Seidel step for the discrete Laplacian with zero boundary values, and the eigenvalue $\cos^2(\pi/n)$ found below agrees with the Young-Varga relation \cite{young,varga,stoer} and with order independence for periodic gossip on trees \cite{anderson,liu}. For the left-to-right order the eigenvector also appears in \cite{trefethen}.

\begin{proof}
Let $\theta=\pi/n$, $s_i=\sin(i\theta)$ and $c=\cos\theta$. Orient each edge $\{i,i+1\}$ of the path on the bond indices toward the bond that comes later in $\prec$. Since this graph is a tree, there are integers $0\le e_i\le n-2$ that increase by one along every oriented edge. Let $z_i=c^{e_i}s_i$ and $z_0=z_n=0$. We claim that the mean height operator of one sweep maps $z$ to $c^2z$. When bond $i$ is used, a neighbor $j$ that came earlier has $e_j=e_i-1$ and already carries the factor $c^2$, and a neighbor that comes later has $e_j=e_i+1$. Either way its current value is $c^{e_i+1}s_j$, so the new value at $i$ is
\[
 c^{e_i+1}\,\frac{s_{i-1}+s_{i+1}}2=c^{e_i+1}\cdot cs_i=c^2z_i,
\]
and induction through the sweep proves the claim. Since $c^{n-2}\to1$, the vectors $z$ and $s$ are comparable uniformly over all orders.

Starting heights are at most $r_i\le(n/2)s_i\le Cnz_i$. After $R=\lceil(n^2/(2\pi^2))(W_n+24\log\log n)\rceil$ sweeps, since $-\log c\ge\pi^2/(2n^2)$, all mean heights are at most
\begin{align*}
 Cn\,c^{2R}
 &\le Cn\exp\Bigl(-\frac{\pi^2R}{n^2}\Bigr)\le Cn\exp\Bigl(-\frac{W_n}2-12\log\log n\Bigr)=C\,\frac{\varepsilon_n\sqrt n}{(\log n)^{12}} .
\end{align*}
Now take $R+2L$ sweeps and leave out the swaps between position blocks in the first $L$ and the last $L$ sweeps, with $K$, $m$, $L$ as in Section~\ref{sec:construct}. Each shortened sweep is a complete sweep inside each block, and the block estimate in the proof of Lemma~\ref{lem:static-skeleton-network} holds for any order within a sweep. So \eqref{eq:static-skeleton-bound} bounds the distance of the shortened network by $\varepsilon_n$, and $L=o(n^2W_n)$. Adding the left-out swaps back cannot move the deck away from uniform, by the censoring inequality \cite[Theorem~1.1]{peres}, see also \cite[Proposition~3.6 and Appendix~A.2]{lacoin}. It applies to our fixed sequence because each fair swap preserves increasing densities, lowers the mean of every increasing test function under a law with increasing density, and preserves stochastic order, and because for increasing densities the event that achieves the total variation distance is an upper set.

For the lower bound, take the sine weights $w_i=n^2s_i$ with $T=\sum_it_i^2$. After $r$ complete sweeps $X=rT$, whatever the orders, and $B/T=\sqrt c/(1-c)$, so Lemma~\ref{lem:energy} gives
\begin{align*}
 r&\ge(1-o(1))\,\frac{B}{4T}\,W_n=(1-o(1))\,\frac{\sqrt c}{4(1-c)}\,W_n=(1-o(1))\,\frac{n^2W_n}{2\pi^2}.
\end{align*}
Between sweeps the swap count grows by at most $n-1$, and extra swaps never increase the distance to uniform, which proves the bound for individual swap counts.
\end{proof}

\begin{corollary}\label{cor:varying-sweeps}
If the order of each complete sweep may change from one sweep to the next, the fastest possible mixing time is $(1/(2\pi^2)+o(1))\,n^2W_n$ sweeps and the slowest possible one is $(1/\pi^2+o(1))\,n^2W_n$ sweeps.
\end{corollary}

\begin{proof}
The lower bound above holds for every sequence of orders, and Theorem~\ref{th:all-fixed-sweeps} attains it. For the upper bound, censor all even bonds in the odd-numbered sweeps and all odd bonds in the even-numbered sweeps, as in the bipartite comparison of \cite[Theorem~3.1]{peres}. What remains is the checkerboard, and with $\lceil n^2(W_n+24\log\log n)/\pi^2\rceil$ middle layers, \eqref{eq:parity}, and block phases at the ends, the same estimates as before apply. To attain it, alternate sweeps that use the odd bonds first with sweeps that use the even bonds first. Consecutive layers of the same parity merge, since a fair swap done twice acts like one, so $r$ sweeps have the kernel of $r+1$ checkerboard layers, and the depth bound of Section~\ref{sec:frontier} gives the slow coefficient.
\end{proof}

\section{Optimality of the checkerboard at finite depth}\label{sec:checkerboard}

Write $C_L^o$ and $C_L^e$ for the first $L$ layers of the checkerboard starting with the odd and with the even bonds, and $d(\cN)$ for the distance of the output of a network $\cN$ from uniform.

\begin{theorem}\label{th:eventually-checkerboard}
For every network $\cN$ of depth at most $L$ and either starting parity $\mathsf p\in\{o,e\}$, we have $d(C_{L+1}^{\mathsf p})\le d(\cN)$. So at every tolerance the checkerboard is within one layer of the optimal depth. For $n\ge3$, the better of $C_L^o$ and $C_L^e$ minimizes $d(\cN)$ over all networks of depth at most $L$ whenever
\begin{equation}\label{eq:checkerboard-threshold}
 L>\frac{n\log(12\pi n^3/c)}{4\sin^2(\pi/n)\,(-\log c)},\qquad\text{where } c=\cos(\pi/n).
\end{equation}
For $n=2$ a single swap already gives a uniform deck.
\end{theorem}

\begin{proof}
Let $P_i$ be the kernel of a fair swap at bond $i$. A fair swap twice acts like one, so $P_i^2=P_i$.

Pad $\cN$ with empty layers to depth $L$. In $C_{L+1}^{\mathsf p}$ each bond is used in every other layer, with a parity that depends on the bond. Move each swap at bond $i$ in layer $t$ to whichever of the layers $t$ and $t+1$ has the right parity for $i$. Two swaps on neighboring bonds in layers $t<t'$ keep their order, since their new layers satisfy $s\le t+1\le t'\le s'$ and $s=s'$ is impossible for opposite parities. Swaps on bonds that share no position commute, so repeated swaps at one bond that land in the same layer can be merged using $P_i^2=P_i$. The result has the kernel of $\cN$ and is obtained from $C_{L+1}^{\mathsf p}$ by leaving out swaps, so the censoring inequality gives $d(C_{L+1}^{\mathsf p})\le d(\cN)$.

Next suppose some layer of $\cN$ uses only one parity, an empty layer included. Complete it to the full layer of that parity, which can only help. If a full odd layer stands next to a layer $A$, the odd swaps in $A$ commute with the even ones, so they can be moved next to the full layer and absorbed using $P_i^2=P_i$, and what is left of $A$ can be completed to the full even layer. Working outward in both directions, we turn $\cN$ into a checkerboard of the same depth, and no step moves the output away from uniform.

It remains to treat networks whose layers all use both parities. Let $\theta=\pi/n$, $s_i=\sin(i\theta)$, $\lambda=-\log c$ and $T=\sum_is_i^2=n/2$. Run the proof of Lemma~\ref{lem:energy} with $w_i=s_i$. Then $\rho_i=c$ and $v_i=\sqrt c\,s_i$, and since $\rho$ is constant we may use the cost $g_i=\lambda$, for which \eqref{eq:jensen} still holds. The energy and Cauchy-Schwarz steps give $\sum_is_i^2\ell_i\le2\lambda\sum_iN_is_i^2$. From the identity, $H_i^{\lfloor n/2\rfloor}\ge r_i/3\ge ns_i/(3\pi)$ for $n\ge3$, and the statistic $F=T^{-1}\sum_is_iH_i^{\lfloor n/2\rfloor}$ has mean zero under $\mu$ and $|F|\le2n$. Its mean at the end is at least
\begin{align*}
 \frac n{3\pi}\cdot\frac1T\sum_is_i^2e^{-\ell_i}
 &\ge\frac n{3\pi}\exp\Bigl(-\frac1T\sum_is_i^2\ell_i\Bigr)\ge\frac n{3\pi}\exp\Bigl(-\frac{2\lambda}T\sum_iN_is_i^2\Bigr),
\end{align*}
and a function bounded by $2n$ changes its mean by at most $4n\,d(\cN)$. Therefore
\begin{equation}\label{eq:mixed-lower}
 d(\cN)\ge\frac1{12\pi}\exp\Bigl(-\frac{2\lambda}T\sum_iN_is_i^2\Bigr).
\end{equation}
To bound $\sum_iN_is_i^2$, let $\beta_i=s_is_{i+1}/(2c)$ for $1\le i\le n-2$ and $\beta_0=\beta_{n-1}=0$. Then $\beta_{i-1}+\beta_i=s_i(s_{i-1}+s_{i+1})/(2c)=s_i^2$, so $\sum_i\beta_i=T/2$, and the smallest $\beta_i$ with $1\le i\le n-2$ is $\beta_1=\sin\theta\sin2\theta/(2\cos\theta)=\sin^2\theta$. A layer is an independent set of bond indices, so it covers each edge of the path at most once, and only the two full parity classes cover every edge. A layer using both parities therefore has $\sum_{i\in I}s_i^2\le T/2-\sin^2\theta$. Summing over the $L$ layers in \eqref{eq:mixed-lower},
\begin{align*}
 d(\cN)
 &\ge\frac1{12\pi}\exp\Bigl(-\frac{2\lambda L}T\Bigl(\frac T2-\sin^2\theta\Bigr)\Bigr)=\frac1{12\pi}\exp\Bigl(-\lambda L\Bigl(1-\frac{4\sin^2\theta}n\Bigr)\Bigr)=\frac1{12\pi}\,c^{(1-4\sin^2\theta/n)L}.
\end{align*}
For either checkerboard, couple the two extreme decks monotonically. Their rank counts start at most $r_i\le ns_i$ apart, and by \eqref{eq:parity} the expected gaps after $L$ layers are at most $nc^{L-1}s_i$. Summing over the $n-1$ sites and $n-1$ thresholds gives $d(C_L^{\mathsf p})\le n^3c^{L-1}$. This is smaller than the bound for networks with mixed layers exactly when
$n^3c^{L-1}<\frac1{12\pi}\,c^{(1-4\sin^2\theta/n)L}$,
$\frac{12\pi n^3}c<c^{-4L\sin^2\theta/n}$, and $\log\frac{12\pi n^3}c<\frac{4L\lambda\sin^2\theta}n$, which is \eqref{eq:checkerboard-threshold}. With the reduction of networks that contain a layer of one parity, this proves the theorem.
\end{proof}

\section*{Use of AI tools}
We acknowledge the use of GPT 6.2 Astra to come up with mathematical arguments. We also used Cognition's Devin agent with the SWE 2.1 model to assist with improving the exposition of the argument. We have checked all mathematical statements and derivations, and take full responsibility for the content.

\begingroup\small
\bibliographystyle{plainurl}
\bibliography{main}
\endgroup
\end{document}